\documentclass[pra]{revtex4}
\usepackage{amssymb}
\usepackage{amsmath}

\begin{document}

\title{The Momentum Operator and Space Translation in 3D Euclidean Space Spanned by General Curvilinear Coordinates  }

\author{M. S. Shikakhwa}
\affiliation{Department of Basic Sciences, TED University\\ Ziya Gökalp Caddesi No:48, 06420, Ankara, Türkiye\\
and Department of Physics, Middle East Technical University, 06531 Ankara,Türkiye }

\begin{abstract}
We provide a unified approach for constructing  the Hermitian vector and canonical components of the momentum operator in 3D Euclidean space spanned by general curvilinear coordinates (GCC's)  from the time derivative of the (mass times) position operator calculated using the Heisenberg equation of motion. We also investigate the relation between these Hermitian canonical momenta and the generalized velocities, which is different than the straightforward Cartesian coordinates case.  We provide a systematic description of constant space translation in GCC's, where we show how and why the  transformation laws for the global physical observables (the full position and  momentum operators) under translation  remain the same, while the components of these operators  have different transformation laws than the Cartesian components.  
\end{abstract}

\maketitle
\section{Introduction}
Quantum mechanics formulated in curvilinear coordinates, while not widely-discussed in most standard undergraduate and graduate textbooks \cite{Griffiths,Gaziorowicz,sakurai} is an inevitable tool in some areas of modern physics. Molecular dynamics is probably the major and oldest area where formulation of the Hamiltonian, in particular the kinetic energy operator in terms of general curvilinear coordinates (GCC's) is essential to model and solve the structures, vibrations and rotations of molecules and describe their spectra \cite{Wilson,Gatti,Meyer68,Harthock85,Nauts85,Chapuisat,Gatti2009,Castro,Matyus}. More recently, and with tiny structures like quantum balls and quantum wires at the nano-scale becoming reality, quantum mechanics formulated in GCC's became an essential tool to model the dynamics of particles living on these intrinsically curved geometries, a fact that led to the development of methods to construct the Hamiltonians and momenta in these geometries \cite{shikakhwa_2019physicaE,shikakhwa2018_commTP,shikakhwa2022_EPJPlus,shikakhwa2024_curve,Costa,Liu2011,Lian,Cortijo}. Additionally, the quantum mechanical problem of a particle with position-dependent mass can be elegantly reformulated \cite{quesne2004} as that of a constant-mass particle moving in an appropriately curved space. While these systems live in non-Euclidean curved spaces, an essential prelude to comprehend them is an understanding of the formulation of quantum systems in Euclidean space spanned by general curvilinear coordinates (GCC's) . \\ 

Central to formulating quantum dynamics in GCC's is the proper definition of the Hermitian momentum operator in these coordinates, which is indeed not simply a simple generalization of the Cartesian expression to ($q$ is a generalized coordinate in GCC's) $-i\hbar\frac{\partial} {\partial q}$. The first systematic construction of the Hermitian form of the momentum in GCC's was probably the pioneering work undertaken by De Witt \cite{DeWitt1,DeWitt2}. De Witt derives the "correct" form of the canonical momentum operator $p_n$ conjugate to the generalized coordinate $q^n$ (see Eq.(\ref{appendix result}) below) starting from the condition that it should satisfy the canonical commutation relations $[q^n,p_m]=i\hbar \delta^n_m$ and be Hermitian. The same expression was later re-derived and elaborated on  using the same or other approaches by several authors\cite{gruber1971,gruber1972a,Leaf,Leaf FP,Nauts85}.  
 Leaf \cite{Leaf}, attempted to provide the connection of these canonical momenta to the vector components of the full momentum vector operator $\vec{p}=-i\hbar\vec{\nabla}$. 

A closely related topic that is almost not discussed at all in the literature is the description of constant space translations in GCC's that we know its - infinitesimal - Cartesian form to be $U=1-\frac{i}{\hbar} \delta \vec{a} \cdot \vec{p}+O\left((\delta a)^{2}\right)$ . With the base vectors in $\vec{p}$ in GCC's being functions of the coordinates, and the components of a constant translation vector, when expressed in GCC's, are generally not constants, ordering  issues and the question of the transformation laws/invariances of observables like position and momentum operators and their components need to be carefully handled.  

The present work first provides a  simple, "natural", new approach  to the derivation of the correct forms of the Hermitian vector and canonical components of the momentum operator in GCC's in a single unified way. Then, it highlights the peculiarities of establishing the relation of the canonical momenta to the generalized velocity operators in GCC's and introduces the correct approach to relate them. We then move to the question of the formulation of space translation with constant vector in GCC's, and demonstrate  how the formalism, the transformation law of various observables/operators under such translation are (un)/altered, providing mathematical proofs and the physical argument behind these.

\section{Hermitian Momentum Operator and Velocity in General Curvilinear Coordinates}

In 3D Euclidean space \(\mathbb{E}^3\), the general curvilinear coordinates of a single particle \(\{q^a\}\) is given by the invertible transformation
\begin{equation}
x^m = x^m(q^1,q^2,q^3), 
\quad
q^a = q^a(x^1,x^2,x^3),
\quad m,a = 1,2,3,
\end{equation}
$x^m$'s are the Cartesian coordinates, with the usual Jacobian relations
\begin{equation}
\frac{\partial x^m}{\partial q^l}\,\frac{\partial q^l}{\partial x^n}
=\delta^m_n,
\quad
\frac{\partial q^a}{\partial x^m}\,\frac{\partial x^m}{\partial q^b}
=\delta^a_b.
\end{equation}
We use the following conventions throughout the article: $\partial_{k} \equiv \frac{\partial}{\partial q^{k}}$; when we want to refer to Cartesian coordinates or derivatives with respect to these, we will write that explicitly.  Also, Einstein summation convention over repeated indices will be adopted when we are using letters from the middle of the alphabets; $j, k, l, m, n \dots$ etc. However, when we use letters from the beginning of the alphabets; $a,b,c\dots$ etc. no summation is implied for repeated indices (we emphasize this by writing, e.g. $a=1..3$) unless we explicitly introduce summation, i.e. $\sum_a$; say. \\
The position vector is given in Cartesian coordinates by the well-known expression: 
\begin{equation}
\vec r(x^m)=x^m\,\hat e_m,
\end{equation}
with $\hat e_m=\frac{\partial\vec r}{\partial x^m}$ being the Cartesian unit vectors. The base vectors and metric tensor of GCC's are given by
\begin{equation}
\vec u_a=\frac{\partial\vec r}{\partial q^a},
\qquad
g_{ab}=\vec u_a\cdot\vec u_b,\qquad a,b=1..3.
\end{equation}
So, the position vector can also be expressed as:
\begin{equation}
\vec r(q^a)=x^m(q^a)\,\frac{\partial\vec r}{\partial q^l}\frac{\partial q^l}{\partial x^m}=\left(x^m(q^a)\frac{\partial q^l}{\partial x^m}\right)\vec u_l
\end{equation}

 \subsection{Derivation of the Hermitian Momentum from the Heisenberg Equations of Motion of the Position Operator }
 The momentum operator,  expressed as usual in terms of the gradient, takes in GCC's the form ($\vec{u}^j=g^{jk}\vec{u}_k$ with $\vec{u}_k$ the base vectors defined above):
  \begin{equation}\label{}
\vec{p}=-i \hbar \vec{\nabla}=-i \hbar \vec{u}^j \partial_{j}
  \end{equation} 
  This operator is necessarily Hermitian regardless of the coordinate system we use, as it is just the gradient operator. However, its components; the scalar $p_a=-i \hbar  \partial_{a}$ and the vector $\vec{p}_a=-i \hbar \vec{u}^a \partial_{a}$ are, as is well-known \cite{DeWitt1,DeWitt2,Leaf,Leaf FP,shikakhwa_2019physicaE} not. We can find the Hermitian forms of all of these operators in a new, simple and intuitive way by investigating $m \frac{d \vec{r}}{d t}=m\vec{v}$ found by applying the Heisenberg equation of motion. In Cartesian coordinates, this returns the momentum operator $\vec{p}=-i\hbar\vec{\nabla}$. In GCC's, the Hamiltonian, with the $\nabla^{2}$ given  by the Laplace-Beltrami operator (we are using the volume element $\sqrt{g}d^3q$ in this work when normalizing the wave function), reads:  
\begin{equation}\label{Hamiltonian}
 H=\frac{-\hbar^2}{2 m} \nabla^{2}+V(\vec{r})=\frac{-\hbar^2}{2 m}\left(\frac{1}{\sqrt{g}} \partial_{k} \sqrt{g} g^{k j} \partial_{j}\right)+V(\vec{r})
\end{equation}
Here, $V(\vec{r})$ is any potential that is function of position coordinates. In this work, the convention that differential operators $\partial_k$ act on everything to their right (including subsequent operators and wavefunctions), unless enclosed with their argument inside parentheses as in $(\partial_k f)$, which denotes an evaluated derivative acting as a multiplicative function, is used throughout this work whenever confusion might arise. The Heisenberg equation of motion for (mass times) the position operator then, upon noting that  $\frac{1}{\sqrt{g}} \partial_{k} \sqrt{g} g^{k j} \partial_{j}=\frac{1}{\sqrt{g}} \left(\partial_{k}(\sqrt{g} g^{k j})\right) \partial_{j}+g^{k j} \partial_{k} \partial_{j}$  reads :

\begin{align}\label{eq:motion}
m \frac{d \vec{r}}{d t} &= \frac{1 }{i \hbar}[\vec{r}, H] = \frac{i \hbar}{2 }\left(\left[\vec{r}, \frac{1}{\sqrt{g}} \left(\partial_{k}(\sqrt{g} g^{k j})\right) \partial_{j}\right] + \left[\vec{r}, g^{k j} \partial_{k} \partial_{j}\right]\right) \\\nonumber
&= -i \hbar\left(\vec{u}^{j} \partial_{j} + \frac{1}{2 \sqrt{g}} \left(\partial_{j} (\sqrt{g} \vec{u}^{j})\right)\right)
\end{align}
which is the gradient (times $-i\hbar$ ) plus a second term . Evidently, this second term must be zero, since the velocity operator of the free particle ( times $m$) in Euclidean space  will always be the momentum operator which is the gradient (times $-i\hbar$ ) regardless of the coordinates used. In fact, we have shown in an earlier work \cite{shikakhwa2024_curve} that this term, which popped up there in a different expression is identically zero. However, it is this particular term that will work to render the various non-Hermitian components $\vec{p}_a=-i \hbar \vec{u}^a \partial_{a},  a=1..3$ of the gradient Hermitian. Indeed, adding each of the three terms in this expression to the corresponding component of the gradient, we get : 
\begin{equation}\label{vector p Hermitian}
\vec{p}_a^{\,H}=-i \hbar\left(\vec{u}^a \partial_a+\frac{1}{2 \sqrt{g}} \left(\partial_a(\sqrt{g} \vec{u}^a)\right)\right), a=1 \ldots 3
\end{equation}
Note that the second terms in the definition of $\vec{p}_a^{\,H}$ are not separately zero; it is only when all these terms are summed over as in Eq.(\ref{eq:motion}) they add up to zero. That  $\vec{p}_a^{\,H}$ defined in Eq.(\ref{vector p Hermitian}) is Hermitian \footnote{Strictly speaking, we should  denote an operator $A$ which satisfies the condition $\langle A \psi \mid \psi\rangle=\langle \psi \mid A\psi\rangle$ symmetric, as having an operator Hermitian or self-adjoint takes more than just satisfying this relation, see \cite{Dennery}, for example. The earlier terminology is widely used and became standard, however, and we use it in this work.} can be seen by investigating why the original $\vec{p}_a=-i \hbar \vec{u}^a \partial_{a}$ ($a=1, \cdots 3$) is not  \cite{shikakhwa2022_EPJPlus,shikakhwa2024_curve}:
\begin{equation}\label{not hermitian}
\begin{aligned}
& \left\langle\psi \mid \vec{p}_a \psi\right\rangle=\int d^{3} q \sqrt{g} \psi^{*}\left(-i \hbar \vec{u}^a \partial_a \psi\right) \\
& =-i \hbar \int d^{3} q \partial_{a}\left(\sqrt{g} \psi^{*} \vec{u}^a \psi\right) 
 +\int d^{3} q \sqrt{g}\left(-i \hbar \vec{u}^a \partial_a \psi\right)^{*} \psi+ 
 \int d^{3}q  \sqrt{g}\left(\frac{-i \hbar}{\sqrt{g}}\left(\partial_a(\sqrt{g} \vec{u}^a)\right) \psi\right)^{*} \psi \\
& =\left\langle\vec{p}_a \psi \mid \psi\right\rangle+\left\langle\frac{-i \hbar}{\sqrt{g}} \left(\partial_a (\sqrt{g} \vec{u}^a)\right) \psi\,\middle|\,\psi\right\rangle
\end{aligned}
\end{equation}

 $\sqrt{g}$ is the determinant of the metric tensor and we have dropped the surface term by imposing the standard boundary conditions  on the wave function at the surface (wave function periodic or vanishing at the boundary). The addition of half the second zero term in the last line of  Eq.(\ref{not hermitian}) to $\vec{p}_a$ as in Eq.(\ref{vector p Hermitian}) evidently renders it Hermitian. So we write:

\begin{equation}\label{Gradient in terms of Hermitians}
 \vec{p}=-i \hbar \vec{\nabla}=m \frac{d \vec{r}}{d t}=\sum_{a=1}^{3} \vec{p}_a^{\,H}
\end{equation}
where the fact that we are summing over all $a$ leads to the reduction of $\sum_{a=1}^{3} \vec{p}_a^{\,H}$ to $-i \hbar \vec{\nabla}$. We note here that in our previous works \cite{shikakhwa_2019physicaE,shikakhwa2018_commTP}, having noted the emergence of the second zero term in the last line of Eq.(\ref{not hermitian}), we have added half of this to $p_a$ by hand to render it Hermitian. What is remarkable in our present derivation is that this term  appears naturally with the \textit{correct one-half factor} in the expression of $\vec{p}$ found from calculating $m \frac{d \vec{r}}{d t}$ as in Eq.(\ref{eq:motion}).\\
It is interesting to note that the second terms in the definitions of $\vec{p}_a^{\,H}$'s given in Eq.(\ref{vector p Hermitian}), and due to the operator expansion $\partial_{a} \vec{u}^{a}=(\partial_{a} \vec{u}^{a})+\vec{u}^{a} \partial_{a}=-\Gamma_{a k}^{a}\vec{u}^{k}+\vec{u}^{a} \partial_{a}$ (where $(\partial_a \vec{u}^a)$ is the evaluated derivative, $k$ but not $a$ is summed over and  $\Gamma_{j k}^{l}$ are the Christoffel symbols of the second kind) might bring up base vectors along other coordinates, e.g. in $\vec{p}_1^{\,H}$ this second term  brings in the base vectors $\vec{u}^2$ and $\vec{u}^3$. As a concrete example, we see in section 4 that $\vec p_{\theta}^{\,H}= -i\hbar\!\left(\frac{\hat e_{\theta}}{r}\,\partial_{\theta}- \frac{1}{2r}\,\hat e_{r}\right)$. Defining what is a scalar (canonical)  component, therefore, is not intuitive as in Cartesian coordinates, to which we turn now.\\
 To find the Hermitian canonical components $p^H_a$, we note that we can symmetrize $\vec{p}_a$ as :
\begin{equation}\label{p_1 hermitian}
\begin{aligned}
\vec{p}_a^{\,H}=&-i \hbar\left(\vec{u}^{a} \partial_{a}+\frac{1}{2 \sqrt{g}} \left(\partial_{a}(\sqrt{g} \vec{u}^{a})\right)\right)=-i \hbar\left(\vec{u}^{a} \partial_{a}+\frac{1}{2 \sqrt{g}} (\partial_{a}\sqrt{g}) \vec{u}^{a}+\frac{1}{2} \partial_{a} \vec{u}^{a}\right) \\
=&-\frac{i \hbar}{2}\left(\vec{u}^{a}\left(\partial_{a}+\frac{\Gamma_{a k}^{k}}{2}\right)+\left(\partial_{a}+\frac{\Gamma_{a k}^{k}}{2}\right) \vec{u}^{a}\right)\quad, a=1..3
\end{aligned}
\end{equation}
where we have used the relation \cite{auckland} $\frac{\Gamma_{a k}^{k}}{2}=\frac{1}{2 \sqrt{g}} (\partial_{a}\sqrt{g})$. In the first line of Eq.(\ref{p_1 hermitian}), the unparenthesized derivative in $\frac{1}{2}\partial_a \vec{u}^a$ is an operator acting on everything to its right via $\partial_a (\vec{u}^a \psi) = (\partial_a \vec{u}^a)\psi + \vec{u}^a \partial_a \psi$, whereas $(\partial_a \sqrt{g})$ and $(\partial_a \vec{u}^a)$ represent evaluated multiplicative derivatives. With this symmetric expression at hand, we identify $-i\hbar\left(\partial_{a}+\frac{\Gamma_{a k}^{k}}{2}\right)=-i\hbar\left(\partial_{a}+\frac{1}{2 \sqrt{g}} (\partial_{a}\sqrt{g})\right)$ as $p_{a}^{H}$; the scalar component of $\vec{p}_a^{\,H}$ and so the canonical momentum conjugate to $q^a$ \cite{DeWitt1, DeWitt2,Leaf}. 
It is straightforward (see  Appendix A.1) to see that one can project the components $p_{a}^{H}$ from $\vec{p}_a^{\,H}$ and $\vec{p}$ by symmetrically dotting with the base vectors $\vec{u}_{a}$ ($ a=1..3$) :

\begin{equation}\label{appendix result}
-i\hbar\left(\partial_{a}+\frac{\Gamma_{ak}^{k}}{2}\right)\equiv p_{a}^{H}=\frac{1}{2}\left(\vec{u}_{a} \cdot \vec{p}^H_a+\vec{p}^H_a \cdot \vec{u}_{a}\right)=\frac{1}{2}\left(\vec{u}_{a} \cdot \vec{p}+\vec{p} \cdot \vec{u}_{a}\right)\quad,a=1..3
\end{equation}
where $\vec{p}=-i \hbar \vec{u}^{j} \partial_{j}$, and again $\vec{p}$ and  $\vec{p}_a$  in the second term in each bracket acts on everything to the right. The above  equation defines how we construct the canonical components of $\vec{p}$.
 Therefore, the momentum operator in GCC's expressed in terms of its Hermitian vector and scalar components can be written as ( note that $j$ is summed over here):

\begin{equation}\label{symmetric gradient}
\vec{p}=-i\hbar\vec{\nabla}=-i \hbar\left(\vec{u}^{j} \partial_{j}+\frac{1}{2 \sqrt{g}} \left(\partial_{j}(\sqrt{g} \vec{u}^{j})\right)\right)=\frac{1}{2}\left(p_{j}^H \vec{u}^{j}+\vec{u}^{j} p_{j}^H\right).
\end{equation}
The expression for the canonical momenta $p_{a}^H$ and its projection from $\vec{p}$ were - as we have noted earlier- derived by other authors \cite{DeWitt1,gruber1971,Leaf,Nauts85}. However, the derivation of the expression for $\vec{p}$ from $m \frac{d \vec{r}}{d t}$ using the Heisenberg equation of motion as in Eq.(\ref{eq:motion}) with the additional zero term that renders each of its vector components Hermitian, and makes it possible to symmetrize $\vec{p}$ as in Eq.(\ref{p_1 hermitian}) is reported, to the best of our knowledge,  for the first time. We argue that this is a more "natural" and unified algorithm for the construction of the Hermitian vector and  canonical  components of $\vec{p}$. To be concrete, in \cite{gruber1971, Nauts85} the authors take $P_a=-i\hbar\partial_{a}$ as the momentum operator, then find its adjoint just as in Eq.(\ref{not hermitian}) to get (their notation is aligned to ours) $P^{\dagger}_a=-i\hbar(\partial_{a}+\frac{1}{\sqrt{g}} (\partial_a\sqrt{g}))$. Then they define the Hermitian momentum  $P^H_a=\frac{1}{2}(P_a+P^{\dagger}_a)=-i\hbar(\partial_{a}+\frac{1}{2\sqrt{g}} (\partial_a\sqrt{g}))$. In our case, the expression for the momentum coming from the dynamics already includes this $\frac{1}{2}$ factor in the second term  needed to establish Hermicity right from the start. 
 \\

\subsection{ The Hermitian Momentum and the Generalized Velocities}
It is indeed a curious question to find the relation between the components of the momentum operator and the generalized velocity operators $\dot{q}^{a}$ ($a=1..3$). In other words,  the quantum version of the classical relation:
\begin{equation}\label{classical velocities}
\vec{p}=m\frac{d \vec{r}}{d t}=m\partial_{k} \vec{r}\dot{q}^{k}=\vec{u}_{k}(m\dot{q}^{k}) . 
\end{equation}
In Cartesian coordinates, the quantum expression is just:

  \begin{equation}\label{catresian velocity full}
 \vec{p}=m\frac{d \vec{r}}{d t}=\hat{e}_{k}(m\dot{x}^{k})
\end{equation}
and evidently allows us, upon finding $m\dot{x}^{k}$ using the Heisenberg equations of motion,  to identify the Cartesian canonical momenta $p^{car}_k$ with their corresponding velocity operators as:
\begin{equation}\label{cartesian velocity components}
 p^{car}_k=-i\hbar \frac{\partial}{\partial x^k}=m\dot{x}^{k}
\end{equation}
However, in GCC's things are different: If one substitutes for $\dot{q}^{k}$ in Eq.(\ref{classical velocities}) the expression obtained by using the Heisenberg equation of motion, then one does not get the expected same expression for the momentum operator of Eq.(\ref{eq:motion}) as can be easily checked. This should not be surprising since, generally,  $\left[\dot{q}^{k}, \partial_{k} \vec{r}\right] \neq 0$ and we need to symmetrize upon applying the chain rule as in Eq.(\ref{classical velocities}) when working with GCC's. Therefore, we proceed as :

\begin{equation}\label{dr/dt}
\begin{aligned}
m\frac{d \vec{r}}{d t} & =\frac{m}{2}\left(\partial_{k} \vec{r} \dot{q}^{k}+\dot{q}^{k} \partial_{k} \vec{r}\right) \\
& =\frac{m}{2}\left(\vec{u}_{k} \dot{q}^{k}+\dot{q}^{k} \vec{u}_{k}\right)\\
& =\frac{m}{2 }\left(\vec{u}^{j} g_{k j} \dot{q}^{k}+\dot{q}^{k} g_{k j} \vec{u}^{j}\right) \\
& =\frac{m}{2 }\left(\vec{u}^{j} \dot{q}_{j}^{R}+\dot{q}_{j}^{L} \vec{u}^{j}\right)
\end{aligned}
\end{equation}
with evident definitions of $\dot{q}_{j}^{R}$ and $\dot{q}_{j}^{L}$. One might be tempted, upon comparing the last line of Eq.(\ref{dr/dt}) above with the symmetric expression of $\vec{p}$ given in Eq.(\ref{symmetric gradient}) to identify  $m\dot{q}_{j}^{R}$ and $m\dot{q}_{j}^{L}$ "by eye" with the canonical momenta $p_{j}^{H}$ in the latter as was done with Cartesian coordinates in Eq.(\ref{cartesian velocity components}). It turns out, however, that this is incorrect as we show below. The Heisenberg equation of motion gives for $\dot{q}^{j}$ upon taking its commutator with the Laplace-Beltrami operator in the Hamiltonian (Eq.(\ref{Hamiltonian})):

\begin{equation}\label{dot q}
\dot{q}^{j}=\frac{-i \hbar}{m}\left(\partial^{j}+\frac{1}{2 \sqrt{g}} \left(\partial_{k}(\sqrt{g} g^{jk})\right)\right)\quad, j=1..3
\end{equation}
 with $\partial^{j}=g^{jk}\partial_k$, and so $\dot{q}_{j}^{R}$ and $\dot{q}_{j}^{L}$ ($j=1..3$) read now:

\begin{equation}\label{dot q's R and L}
\begin{aligned}
\dot{q}_{j}^{R} & =g_{k j} \dot{q}^{k}=\frac{-i \hbar}{m}\left(\partial_{j}+\frac{1}{2 \sqrt{g}} (\partial_{j}\sqrt{g})+\frac{1}{2} g_{j k}(\partial_{l} g^{l k})\right) \\
& =\frac{1}{m}\left(p_{j}^{H}+\frac{-i \hbar}{2} g_{j k}(\partial_{l} g^{l k})\right) . \\
\dot{q}_{j}^{L} & = \dot{q}^{k}g_{k j}=\frac{1}{m}\left(p_{j}^{H}-i \hbar(\partial^{k} g_{k j})-\frac{i \hbar}{2} g_{j k}(\partial_{l} g^{l k})\right)\\
&=\frac{1}{m}\left(p_{j}^{H}+\frac{i \hbar}{2} g_{j k}(\partial_{l} g^{l k})\right)=(\dot{q}_{j}^{R})^\dagger
\end{aligned}
\end{equation}
We show in Appendix A.2 how we passed to the last line of the expression for $\dot{q}_{j}^{L}$. So, $\dot{q}_{j}^{L}$ and   $\dot{q}_{j}^{R}$ are the Hermitian conjugates of one another, and none of them is equal to $p_{j}^{H}$. Upon substituting the explicit expressions of these latter operators into Eq.(\ref{dr/dt}) we immediately get a delicate cancellation of the non-Hermitian parts in $\dot{q}_{j}^{L}$ and   $\dot{q}_{j}^{R}$ resulting in:
\begin{equation}\label{dr/dt result}
m \frac{d \vec{r}}{d t}=\frac{m}{2 }\left(\vec{u}^{j} \dot{q}_{j}^{R}+\dot{q}_{j}^{L} \vec{u}^{j}\right)=\frac{1}{2}\left(\vec{u}^{j} p_{j}^{H}+p_{j}^{H} \vec{u}^{j}\right)=\vec{p}=-i\hbar\vec{\nabla}
\end{equation}

  The above derivation makes it clear that only  upon symmetrizing as in Eq.(\ref{dr/dt}), we get $m\frac{d \vec{r}}{d t}$ given in that equation equal to the correct momentum operator, as it needs this symmetrization to have the non-Hermitian terms that appear in $\dot{q}_{j}^{L}$ and   $\dot{q}_{j}^{R}$ in Eq. (\ref{dot q's R and L}) cancelling each other. We also see that, unlike the Cartesian case, none of $\dot{q}^k,\dot{q}_{j}^{L},\dot{q}_{j}^{R}$ is equal to $p_j^{H}/m$ ( unless, of course, it happens that $g_{j k}(\partial_{l} g^{l k})=0$ where then we have $\dot{q}_{j}^{L}=\dot{q}_{j}^{R}=p_j^{H}/m$; an example where this happens is Polar coordinates which is discussed in a later section). This does not mean that we can not find Hermitian components of the velocity vector $\dot{\vec{r}}$. Indeed, a Hermitian component $\dot{q}_j$ that is equal to $p_j^{H}/m$ can be obtained from $m \frac{d \vec{r}}{d t}$ given by Eq.(\ref{dr/dt}) involving $\dot{q}_{j}^{L}$ and $\dot{q}_{j}^{R}$ upon using the correctly symmetrized definition of the component:  
  
  \begin{eqnarray}
   \dot{q}_{j}&\equiv&  \frac{1}{2m}(\vec{u}_{j}\cdot\dot{\vec{r}}+\dot{\vec{r}}\cdot\vec{u}_{j})\\\nonumber
   &=&\frac{1}{2m}\left(\vec{u}_{j}\cdot\left(\vec{u}^{k} \dot{q}_{k}^{R}+\dot{q}_{k}^{L} \vec{u}^{k}\right)+\left(\vec{u}^{k} \dot{q}_{k}^{R}+\dot{q}_{k}^{L} \vec{u}^{k}\right)\cdot\vec{u}_{j}\right)\\\nonumber
   &=&p_j^{H}/m
  \end{eqnarray}\label{correct velocities}
The symmetrization in contracting with $\vec{u}_{j}$  acts to cancel out the non-Hermitian parts in  the generalized velocities $\dot{q}_{j}$.

The canonical commutation relations (CCR's) are satisfied as is well-known \cite{DeWitt1} for the definition, Eq. ( \ref{appendix result}), of $p_{a}^H$. Indeed:

\begin{equation}\label{}
\begin{aligned}
& {\left[q^{a}, p_{b}^H\right]=i \hbar \delta^a_b} \\
& {\left[p_{a}^H, p_b^H\right]=0 .}
\end{aligned}
\end{equation}
While the above CCR's are just the same as the Cartesian ones, we can readily compute two commutators that are entirely different from their corresponding (vanishing)  Cartesian ones; the commutator of the canonical momenta with the full momentum  operator, and with the vector components of momentum operator, respectively,  do not vanish:
\begin{equation}\label{non-vanishing CR1}
 [p_a^H,\vec{p}\,]=\hbar^2\vec{u}^{\,j}\left(\Gamma_{aj}^k\partial_k+\frac{1}{2}\partial_j\Gamma_{ak}^k\right)
\end{equation}
\begin{equation}\label{non-vanishing CR2}
 [p_a^H,\vec{p}^{\,H}_b]=\frac{i\hbar}{2}\left(\vec{u}^{\,k} \Gamma_{ak}^b p^H_b+ p^H_b \Gamma_{ak}^b \vec{u}^{\,k}\right) 
\end{equation}
These results, mean that, unlike in Cartesian coordinates, in GCC's it is not possible to find mutual  eigenstates of $\vec{p},\vec{p}^{\,H}_a $, and $p_a^H$.  The physics behind this will become clear in the next section when we discuss space translation  in GCC's and the role of momentum . It is worth mentioning here that the work \cite{Leaf FP} attempts to find eigenstates of $p_a^H$ that are not eigenstates of $\vec{p}$, the interested reader might refer to the article.

\section{Translation and the Momentum operator in GCC}
In this section, we move to the discussion of the peculiarities that result when one describes space translation in quantum mechanics using GCC's, even in a Euclidean space. We first, however, need to provide a short review of the standard treatment of infinitesimal space translations  in Cartesian coordinates.  A translation by an infinitesimal constant vector $\delta \vec{a}$ is effected in quantum mechanics by the unitary operator $U=1-\frac{i}{\hbar} \delta \vec{a} \cdot \vec{p}+O\left((\delta a)^{2}\right)$. This operator, acting on a wavefunction $\psi(\vec{r})$ maps it into $U \psi(\vec{r})=\psi(\vec{r}+\delta \vec{a})$.
In Cartesian coordinates $\delta \vec{a}=\delta a_{m} \hat{e}_{m}$ ( $\hat{e}_{m}$ are the Cartesian unit vectors defined earlier)
with $\delta a_{m}$'s being the \textit{constant} components in these coordinates, giving $\delta \vec{a} \cdot \vec{p}=-i \hbar \delta a^{m} \frac{\partial}{\partial x^{m}}$.
The transformation of $\psi(\vec{r})$ under translation as well as the geometrical fact that consecutive translations along two directions commute, lead, respectively, to the commutators:

\begin{equation}\label{p transformations Cartesian}
\begin{gathered}
U \psi(\vec{r})=\psi(\vec{r}+\delta \vec{a}) \longrightarrow[\vec{r}, \delta \vec{a} \cdot \vec{p}]=i \hbar \delta \vec{a} \\
U(\delta \vec{a}) U(\delta\vec{b})=U(\delta \vec{b}) U(\delta \vec{a}) \longrightarrow[\delta \vec{a} \cdot \vec{p}, \delta \vec{b} \cdot \vec{p}]=0 .
\end{gathered}
\end{equation}

From the second of the above equations, it follows in Cartesian coordinates that

\begin{equation}\label{p commutator cartesian}
\left[p_{m}, p_{n}\right]=-\hbar^{2}\left[\frac{\partial}{\partial x^{m}}, \frac{\partial}{\partial x^{n}}\right]=0
\end{equation}

Eq. (\ref{p transformations Cartesian} ) in these coordinates, with $\hat{e}_{m}$'s and  $\delta a_{m}$'s constants, also implies:

\begin{equation}\label{x transformation}
\left[x_{m}, \delta \vec{a} \cdot \vec{p}\right]=i \hbar \delta a_{m}, m=1 \ldots 3 .
\end{equation}
indicating that each coordinate $x_m$ transforms under translation by the constant component $\delta a_m$ of $\delta \vec{a}$. 
For the same reason, Eq. (\ref{p transformations Cartesian}), also implies in Cartesian coordinates :

\begin{equation}\label{trensformation of p}
[\delta \vec{a} \cdot \vec{p}, \vec{p}\,]=0=\left[\delta \vec{a} \cdot \vec{p}, p^{2}\right]
\end{equation}

So the translational invariance of the momentum follows,
\begin{equation}\label{p invariance}
U^{-1} \vec{p}\, U=\vec{p}
\end{equation}
 and,

\begin{equation}\label{p^2 invariance}
U^{-1} p^{2} U=U^{-1} \vec{p} \cdot \vec{p}\, U=U^{-1} \vec{p}\, U \cdot U^{-1} \vec{p}\, U=p^{2}
\end{equation}

where $U^{-1}=U^{\dagger}$, and  we have noted that to order $(\delta a)^{2}, U^{-1} U=1$. Note that in Cartesian coordinates, each component $p_m$ of the momentum operator is invariant by itself under translation:
\begin{equation}\label{invariance of components of p Cartesian}
[\delta \vec{a} \cdot \vec{p}, p_m]=0
\end{equation}

In GCC's, with components of  $\delta \vec{a}$ (see below) and the base vectors of $\vec{p}$ being all functions of the generalized coordinates, and with the coordinates themselves being, generally, curved, one might expect to have many properties of translation drastically different when describing it using GCC's. A minute thought, however, would reveal that this need not be so:   A translation by a constant $\delta \vec{a}$ is a physical or geometrical action that is independent of the coordinates that we use to dress it. Similarly, commutativity of space translations along different directions is also a geometrical property that holds irrespective of what coordinates we use. So, we expect the major \textit{global} effects of translation with a constant vector on the physical observables, like those given bu Eq.(\ref{p transformations Cartesian}) to be the same in both Cartesian and GCC's.  We move now to investigate infinitesimal constant space  translation in GCC's.   

The constant vector $\delta \vec{a}$ can be expressed in GCC's by starting from the Cartesian form and applying coordinate transformation as follows:

\begin{equation}\label{}
\begin{aligned}
\delta \vec{a} & =\delta a_{m} \hat{e}_{m}=\delta a_{m} \frac{\partial \vec{r}}{\partial x^{m}} \\
& =\delta a_{m} \frac{\partial \vec{r}}{\partial q^{l}} \frac{\partial q^{l}}{\partial x^{m}}=\left(\delta a_{m} \frac{\partial q^{l}}{\partial x^{m}}\right) \frac{\partial \vec{r}}{\partial q^{l}} \\
& =\delta \tilde{a}^{l} \vec{u}_{l} 
\end{aligned}
\end{equation}

where, $\delta \tilde{a}^{l}=\delta a_{m} \frac{\partial q^{l}}{\partial x^{m}}$ and $\vec{u}_{l}=\frac{\partial \vec{r}}{\partial q^{l}}=\partial_l \vec{r}$.

From the above expression, it is evident that $\delta \tilde{a}^{l}=\delta \tilde{a}^{l}(q^k)$ are not constants. Regardless of this, we still have the following holding even in GCC's:

\begin{equation}\label{derivatives of a}
\begin{aligned}
& \vec{\nabla} \cdot \delta \vec{a}=0 \\
& \partial_{a} \delta \vec{a}=0
\end{aligned}
\end{equation}

The first one is rather obvious, as it is the divergence of a constant vector; it is a geometrical invariant that is independent of the coordinate system. It is due to this result that we write  the translation operator in GCC's $U=1-\frac{i}{\hbar} \delta \vec{a} \cdot \vec{p}+O\left((\delta a)^{2}\right)$ rather than $U=1-\frac{i}{\hbar}\frac{1}{2}( \delta \vec{a} \cdot \vec{p}+ \vec{p} \cdot \delta\vec{a})+O\left((\delta a)^{2}\right)$.
The second of Eqs.(\ref{derivatives of a}) holds also for the same reason. However, with $\delta \tilde{a}^{l}$'s being functions of $q^{k}$ 's this might be harder to see at first glance. To prove it one just applies the chain rule,

\begin{equation}\label{}
\partial_{a} {\delta} \vec{a}=\frac{\partial(\delta \vec{a})}{\partial q^{a}}=\frac{\partial(\delta \vec{a})}{\partial x^{m}} \frac{\partial x^{m}}{\partial q^{a}}=0
\end{equation}

since the components $\delta {a}^{m}(m=1 \cdots 3)$ of $\delta \vec{a}$ are just constants in Cartesian coordinates .

The following major commutation relations ( Eqs.(\ref{p transformations Cartesian}) and (\ref{trensformation of p}))  hold also in GCC's for the same reason that Eq.(\ref{derivatives of a}) holds; constant  translation are physical and so their global effect on observables is independent of coordinates:
\begin{equation}\label{major global commutators GCC}
\begin{aligned}
 [\vec{r}, \delta \vec{a} \cdot \vec{p}]=&i \hbar \delta \vec{a}  \\
 [\delta \vec{a} \cdot \vec{p}, \delta \vec{b} \cdot \vec{p}]=&0\\
[\delta \vec{a} \cdot \vec{p}, \vec{p}]=&0=\left[\delta \vec{a} \cdot \vec{p}, p^{2}\right] \\
\end{aligned}
\end{equation}
 Nevertheless, and since verifying them directly in GCC's is not a trivial task, we provide derivation of these in  Appendix A.3. As a result of the validity of the above commutators of $\vec{r}$ and $\vec{p}$, the invariance of $\vec{p}$ and $p^2$ under constant space translations as manifested in Eqs.(\ref{p invariance}) and (\ref{p^2 invariance}) holds also in GCC's. All of this is just the manifestation of the arguments we made earlier that the effect of translation on the full position and momentum operators is the same regardless of the coordinate system used to express these operators given that the space is Euclidean. This, though obvious, is reported - and demonstrated explicitly- for the first time to the best of our knowledge.\\
Two transformation laws, however, can not be taken to hold directly in GCC's based on them holding in Cartesian coordinates. These are the transformations of the individual coordinates and momenta in GCC; $U^{-1} q^{a} U$ and $U^{-1} p_{a}^{H} U$, which boil down to calculating $\left[\delta \vec{a} \cdot \vec{p}, p_{a}^{H}\right]$ and $\left[\delta \vec{a} \cdot \vec{p}, q^{a}\right]$, respectively:
\begin{equation}\label{curved p transformation}
\begin{aligned}
{\left[\delta \vec{a} \cdot \vec{p}, p_{a}^H\right] } & =-\hbar^{2}\left[\delta \tilde{a}^{l} \partial_{l}, \partial_{a}+\frac{1}{2}\Gamma_{a k}^{k}\right] \\
& =-\hbar^{2}\left(\left[\delta \tilde{a}^{l}, \partial_{a}\right] \partial_{l}+\delta \tilde{a}^{l}\left[\partial_{l}, \frac{\Gamma_{a k}^{k}}{2}\right]\right) \\
& =\hbar^{2}\left((\partial_{a} \delta \tilde{a}^{l}) \partial_{l}-\frac{1}{2}\delta \tilde{a}^{l}(\partial_{l} \Gamma_{a k}^{k})\right)
\end{aligned}
\end{equation}
This is, unlike the Cartesian counterpart (Eq.(\ref{invariance of components of p Cartesian})) , not zero, rather a complicated function of the generalized coordinates. The transformation law of the vector components $\vec{p}_{a}^{\,H}$ is even more complex. These results should not be surprising in view of the commutation relations presented in Eqs.(\ref{non-vanishing CR1}) and (\ref{non-vanishing CR2}). 
As for the transformation of $q^{a}$, we have:

\begin{equation}\label{curved q transformation}
\left[\delta \vec{a} \cdot \vec{p}, q^{a}\right]=\delta \tilde{a}^{l}\left[p_{l}, q^{a}\right]=-i \hbar \delta \tilde{a}^{a}
\end{equation}

While this last transformation law of the generalized coordinates $q^a$ looks similar to the Cartesian one, Eq. ( \ref{x transformation}), we need to keep in mind that $\delta \tilde{a}^{a}$' s are not constants here, as in the Cartesian case.
Actually, the above results for the transformation laws of the components of generalized coordinates and momenta should be expected. This is because in GCC's, unlike in Cartesian coordinates, the whole translation by $\delta \vec{a}$, but \textit{not} by its individual components, is the constant translation. So, individual components of the momentum operator, even if Hermitian, \textit{do not separately} generate constant translations as is the case with the Cartesian ones. Consequently, different general curvilinear coordinates do not get translated by constant amounts individually, even though the full position vector $\vec{r}$ does. This is the physics behind the non-commutativity of the momentum with its canonical components reported in Eqs.(\ref{non-vanishing CR1}) and (\ref{non-vanishing CR2}), with the consequence of the impossibility of constructing mutual eigenstates of $\vec{p}$ and $p_a$'s; the latter do not generate constant translations, or put in other words, they are  not necessarily \textit{linea}r momenta. Indeed,   in polar coordinates which we discuss in the next section $p_{\theta}$ is - as well-known-  an angular momentum.

\section{Applying the Formalism to Plane Polar Coordinates}

The simplest example to which we can apply our results is polar coordinates (PC's) $x^{m}=(\,r\cos\theta,\,r\sin\theta),  m=1,2$

In this coordinate system, the base vectors expressed in terms of the polar unit vectors read:
\begin{equation}
\vec u_{r}= \vec u^{\,r}=\hat e_{r};\quad  \vec u_{\theta}= r\,\hat e_{\theta};\quad
\vec u^{\,\theta}= \frac{1}{r}\hat e_{\theta}
\end{equation}
Also, the metric tensor, its determinant and the non-zero Christoffel symbols are:
\begin{equation}
g_{ab} =
\begin{pmatrix}
1 & 0 \\
0 & r^2
\end{pmatrix}
\qquad \sqrt{g}=r, 
\qquad
\Gamma^{r}_{\theta\theta}=-r,
\quad
\Gamma^{\theta}_{r\theta}=\Gamma^{\theta}{}_{\theta r}= \frac{1}{r},
\end{equation}

This gives for the Hermitian momentum components and the vector components (Eqs.(\ref{appendix result}) and (\ref{vector p Hermitian})), respectively :
\begin{equation}\label{canonical polar p's}
p^{\!H}_{\,r}= -i\hbar\!\left(\partial_{r}+\frac{1}{2r}\right),\qquad p^{\!H}_{\,\theta}= -i\hbar\,\partial_{\theta}.
\end{equation}
and,\\
\begin{equation}\label{polar vector p's}
\vec p_{r}^{\,H}= -i\hbar\!\left(\hat e_{r}\,\partial_{r}+ \frac{1}{2r}\,\hat e_{r}\right), 
\qquad
\vec p_{\theta}^{\,H}= -i\hbar\!\left(\frac{\hat e_{\theta}}{r}\,\partial_{\theta}- \frac{1}{2r}\,\hat e_{r}\right).
\end{equation}

Note the appearance of a "component" along $\hat{e}_r$ in $\vec p_{\theta}^{\,H}$ above as we have discussed in the text (see the discussion following Eq.(\ref{Gradient in terms of Hermitians})). It disappears, however, when we find the right canonical component $p^{\!H}_{\,\theta}$ in Eq.(\ref{canonical polar p's}). Right- and left-velocities (Eq.(\ref{dot q's R and L})) turn out, as we have mentioned earlier in the text, to be  equal in PC's to the corresponding Hermitian components of the momentum:
\begin{equation}
\dot r=\frac{1}{m}\,p^{\,H}_{r},
\qquad
\dot\theta=\frac{1}{m}\,p^{\,H}_{\theta}.
\end{equation}
The CCR's clearly hold :
\[
[\,r,p^{\,H}_{r}]=i\hbar,
\quad
[\,\theta,p^{\,H}_{\theta}]=i\hbar,
\quad
[\,p^{\,H}_{r},p^{\,H}_{\theta}]=0.
\]

A \emph{constant} Cartesian  infinitesimal translation vector \(\delta\vec a=\delta a_1\,\hat e_{1}+\delta a_2\,\hat e_{2}\) has \textit{non-constant} polar components
\[
\delta \tilde{a}^r      =\delta a_1\cos\theta+\delta a_2\sin\theta,
\qquad
\delta \tilde{a}^{\theta}= \frac{-\,\delta a_1\sin\theta+\delta a_2\cos\theta}{r}.
\]
The derivatives of the polar components are:
\[
\partial_{r}\delta \tilde{a}^r=0,
\quad
\partial_{r}\delta \tilde{a}^{\theta}=-\frac{\delta \tilde{a}^{\theta}}{r},
\quad
\partial_{\theta}\delta \tilde{a}^r=r\delta \tilde{a}^{\theta},
\quad
\partial_{\theta}\delta \tilde{a}^{\theta}=-\frac{\delta \tilde{a}^r}{r}.
\]
and using these one verifies immediately that the derivative of the full vector vanishes,
\(
\partial_{a}(\delta \tilde{a}^r\,\vec u_{r}+\delta \tilde{a}^{\theta}\,\vec u_{\theta})=0,a=r,\theta,
\)
as per Eq.(\ref{derivatives of a}).
We can now readily compute the commutators in Eq.(\ref{curved p transformation}) in PC's:
\begin{equation}
\begin{aligned}
[\delta\vec a\!\cdot\!\vec p,\,p^{\,H}_{r}]
      &=\hbar^{2}\Bigl[-\frac{\delta \tilde{a}^{\theta}}{r}\,\partial_{\theta}
                        +\frac{\delta \tilde{a}^r}{2r^{2}}\Bigr], \\[4pt]
[\delta\vec a\!\cdot\!\vec p,\,p^{\,H}_{\theta}]
      &=\hbar^{2}\Bigl[r\delta \tilde{a}^{\theta}\,\partial_{r}
                        -\frac{\delta \tilde{a}^r}{r}\,\partial_{\theta}\Bigr].
\end{aligned}
\end{equation}
and the \textit{non-constant} translations of the coordinates themselves (Eq.(\ref{curved q transformation})):
\begin{equation}\label{}
[\delta\vec a\!\cdot\!\vec p,\,r]=-i\hbar\,\delta \tilde{a}^r,
\qquad
[\delta\vec a\!\cdot\!\vec p,\,\theta]=-i\hbar\,\delta \tilde{a}^{\theta}.
\end{equation}
These give the expected \textit{non-constant} infinitesimal shifts
\(U^{-1}r\,U=r+\delta \tilde{a}^r\) and \(U^{-1}\theta\,U=\theta+\delta \tilde{a}^{\theta}\).

\section{Results and conclusions}
We have demonstrated that the Hermitian vector components of the momentum operator can be obtained from calculating  (mass times) the time derivative of the position operator, $m\frac{d \vec{r}}{d t}$, using the Heisenberg equation of motion. The equation of motion (Eq.(\ref{eq:motion})) returns, in addition to the gradient, a zero-valued sum of terms, and when these terms are distributed among the (non-Hermitian) components of the gradient, each renders the corresponding component Hermitian, thus providing the corresponding Hermitian vector components of the momentum operator (Eq.(\ref{vector p Hermitian})). When these vectors are symmetrized as in Eq.(\ref{p_1 hermitian}) their scalar components  are the Hermitian canonical momenta. We argue that this is a very natural and intuitive way of getting both the Hermitian vector and canonical components of the momentum operator in GCC's in one single shot. This is in contrast with earlier approaches where the canonical momenta are first constructed by hand from derivatives by adding a tailored function of generalized coordinates to the derivatives to render them Hermitian, then constructing the vector components by forming symmetric combinations with the base vectors \cite {DeWitt1,DeWitt2,Leaf}. We have also shown how to find the generalized velocities $\dot{q}^{k}$'s in GCC's  as components of $\frac{d \vec{r}}{d t}$ correctly, by emphasizing that due to $\left[\dot{q}^{k}, \partial_{k} \vec{r}\right] \neq 0$ we need to symmetrize the derivation as in Eq.(\ref{dr/dt}). We eventually showed that indeed they are equal to the canonical momenta (divided by mass). Finally, we have considered the question of the construction of the operator for space translation  by a constant vector in GCC's, and the translational invariance of the position and momentum operators and their components. With invariance under such a translation  being a consequence of the isotropy of Euclidean space, we argued and explicitly demonstrated  that the full position and momentum operators are indeed invariant in GCC's, just as in Cartesian coordinates  under constant space translation. However, the canonical (scalar) and vector Hermitian components of the momentum are , generally, not invariant under this  translation. The generalized coordinates transform, but , unlike the case in Cartesian coordinates, with, generally, non-constant amount. This is due to the fact that in GCC's, unlike in Cartesian coordinates, the whole translation by $\delta \vec{a}$, but \textit{not} by its individual components, is the constant translation. So, individual components of the momentum operator, even if Hermitian, \textit{do not separately} generate constant translations as is the case with the Cartesian ones. Consequently, different general curvilinear coordinates do not get translated by constant amounts individually, even though the full position vector $\vec{r}$ does. This is the physics behind the non-commutativity of the momentum with its canonical components reported in Eqs.(\ref{non-vanishing CR1}) and (\ref{non-vanishing CR2}), with the consequence of the impossibility of constructing mutual eigenstates of $\vec{p}$ and $p_a$'s; the latter do not generate constant translations, or put in other words, they are  not necessarily \textit{linear} momenta. The results of the present work indeed form a starting point for considering the more general non-Euclidean spaces. This is under current investigation.

\section*{Acknowledgments}
The author thanks the colleagues at the Department of Physics of METU; Prof. Dr. S.Turgut for very helpful and stimulating discussions and for reading the manuscript, and Prof. Dr.T.Aliev for reading an earlier version of the manuscript and useful comments. 

\section*{Appendix}
\subsection*{A.1 Derivation of  $p_a^{H}=\frac{1}{2}\left(\vec{u}_a \cdot \vec{p}^{\,H}_b+\vec{p}^{\,H}_b\cdot \vec{u}_a\right)$ that leads to Eq.(\ref{appendix result}):}
It is easiest to start with the form of $\vec{p}^{\,H}_b$ given in the first line of Eq.(\ref{p_1 hermitian}). Using the operator identity $\partial_{b} \vec{u}^{b}=(\partial_{b} \vec{u}^{b})+\vec{u}^{b} \partial_{b}=-\Gamma_{b k}^{b}\vec{u}^{k}+\vec{u}^{b} \partial_{b}$, where $(\partial_b \vec{u}^b)$ is the evaluated derivative, we then have:
\begin{equation*}
\begin{aligned}
\frac{1}{2}\left(\vec{u}_a \cdot \vec{p}^{\,H}_b+\vec{p}^{\,H}_b\cdot \vec{u}_a\right)=&\frac{-i\hbar}{2}\left(\vec{u}_a\cdot\left(\vec{u}^b\partial_b+\frac{1}{2}\Gamma_{bk}^k\vec{u}^b+
\frac{1}{2}(\partial_b\vec{u}^b)\right)\right)\\
+&\frac{-i\hbar}{2}\left(\left(\vec{u}^b\partial_b+\frac{1}{2}\Gamma_{bk}^k\vec{u}^b+
\frac{1}{2}(\partial_b\vec{u}^b)\right)\cdot\vec{u}_a\right)
\end{aligned}
\end{equation*}
Expressing the $(\partial_b\vec{u}^b)$ in terms of the Christoffel symbols, contracting with $\vec{u}_a$'s and noting that $\vec{u}^b\cdot\vec{u}_a=\delta_a^b$...etc. we get:
\begin{equation*}
\begin{aligned}
\frac{1}{2}\left(\vec{u}_a \cdot \vec{p}^{\,H}_b+\vec{p}^{\,H}_b\cdot \vec{u}_a\right)=&\frac{-i\hbar}{2}\left(2\delta_a^b \partial_b+\delta_a^b \Gamma_{bk}^k\right)\\
+&\frac{-i\hbar}{2}\left(-\frac{1}{2}\Gamma_{bk}^b\delta_a^k+\Gamma_{ba}^k\delta_k^b-\frac{1}{2}\Gamma_{bk}^b\delta_a^k\right)
\end{aligned}
\end{equation*}
Upon contracting the base vectors, the terms in the second bracket cancel out for any indices $a$ and $b$ (since $-\frac{1}{2}\Gamma_{ba}^b + \Gamma_{ba}^b - \frac{1}{2}\Gamma_{ba}^b = 0$), leaving:
 
 \begin{equation*}
  \frac{1}{2}\left(\vec{u}_a \cdot \vec{p}^{\,H}_b+\vec{p}^{\,H}_b\cdot \vec{u}_a\right)=-i\hbar \delta_a^b \left(\partial_b+\frac{1}{2}\Gamma_{bk}^k\right)= \delta_a^b p_b^{H} = \delta_a^b p_a^{H}
 \end{equation*}
Setting $b=a$ yields the first relation in Eq.(\ref{appendix result}), while explicitly summing over $b=1..3$ yields the projection from the full momentum vector $\vec{p}$ in the second relation of Eq.(\ref{appendix result}).

\subsection*{A.2 Deriving the expression for $\dot{q}_{j}^{L}$ in the last line of Eq.(\ref{dot q's R and L}):}
Start with the expression:
$$
\dot{q}_{j}^{L}  = \dot{q}^{k}g_{k j}=\frac{1}{m}\left(p_{j}^{H}-i \hbar(\partial^{k} g_{k j})-\frac{i \hbar}{2} g_{j k}(\partial_{l} g^{l k})\right)
$$

Consider the term
$$
\begin{aligned}
(-i \hbar)(\partial^{k} g_{k j})&=(-i \hbar)g^{kl}(\partial_{l} g_{k j})\\
&=-i \hbar \left[\partial_{l}(g^{kl} g_{k j}) - (\partial_{l}g^{kl}) g_{k j}\right]\\
&=(-i \hbar)\partial_{l}(\delta_j^l)+(i \hbar)(\partial_{l}g^{kl}) g_{k j}\\
&=(i \hbar)(\partial_{l}g^{kl}) g_{k j}\\
&=(i \hbar)g_{jk}(\partial_{l}g^{lk})
\end{aligned}
$$
This is just minus twice the third term in the expression for $\dot{q}_{j}^{L}$ we started with , and we have set the derivative of the Kronecker delta to zero. Plugging it into the equation for $\dot{q}_{j}^{L}$ we started with to get the desired result: 

$$
\dot{q}_{j}^{L}=\frac{1}{m}\left(p_{j}^{H}+\frac{i \hbar}{2} g_{j k}(\partial_{l} g^{l k})\right)=(\dot{q}_{j}^{R})^\dagger
$$

\subsection*{A.3 Verifying explicitly that all of the three commutators in Eq.(\ref{major global commutators GCC}) hold in GCC's:}
 We start with the simplest and rather obvious one:\\
\[
[\delta \vec{a} \cdot \vec{p}, \vec{r}]=-i \hbar \delta \tilde{a}^k(\partial_k \vec{r})=-i \hbar \delta \tilde{a}^k \vec{u}_k=-i \hbar \delta \vec{a}
\]
\\
We now consider the second commutator $[\delta \vec{a} \cdot \vec{p}, \vec{p}]$
$$
\begin{aligned}
{[\delta \vec{a} \cdot \vec{p}, \vec{p}] } & =-\hbar^2\left[\delta \tilde{a}^k \partial_k, \vec{u}^j \partial_j\right] \\
& =-\hbar^2\left(\delta \tilde{a}^k\left[\partial_k, \vec{u}^j\right]\partial_j+\vec{u}^j\left[\delta \tilde{a}^k, \partial_j\right] \partial_k\right) \\
& =-\hbar^2\left(\delta \tilde{a}^k(\partial_k \vec{u}^j) \partial_j-\vec{u}^j(\partial_j \delta \tilde{a}^k) \partial_k\right) \\
& =-\hbar^2\left(-\delta \tilde{a}^k \Gamma_{k l}^j \vec{u}^l \partial_j-\vec{u}^j(\partial_j \delta \tilde{a}^k) \partial_k\right) \\
& =+\hbar^2\left(\vec{u}^j\left(\Gamma_{l j}^k \delta \tilde{a}^l+\partial_j(\delta \tilde{a}^k)\right) \partial_k\right) \\
& =\hbar^2 \vec{u}^j\left((\partial_j\delta \vec{a}) \cdot \vec{u}^k \partial_k\right)=0
\end{aligned}
$$
The zero follows upon recalling that $\partial_j(\delta \vec{a})=0$ as per Eq. (\ref{derivatives of a} ). In the derivation, we have made use of the well-known identity $\partial_k \vec{u}^j=-\Gamma_{k l}^j \vec{u}^l$, played with the dummy indices, and  have noted that 
$\partial_j(\delta \vec{a})=\partial_j\left(\delta \tilde{a}^l \vec{u}_l\right)=\left(\partial_j \delta \tilde{a}^l\right) \vec{u}_l+\delta \tilde{a}^l \partial_j \vec{u}_l$
\\
The last commutator in Eq.(\ref{p transformations Cartesian}) can also be verified:
$$
\begin{aligned}
& {[\delta \vec{a} \cdot \vec{p}, \delta \vec{b} \cdot \vec{p}]=-\hbar^2\left(\delta \tilde{b}^j\left[\delta \tilde{a}^k, \partial_j\right] \partial_k+\delta \tilde{a}^k\left[\partial_k, \delta \tilde{b}^j\right] \partial_j\right)} \\
& =-\hbar^2\left(-\delta \tilde{b}^j \partial_j(\delta \tilde{a}^k) \partial_k+\delta \tilde{a}^k \partial_k(\delta \tilde{b}^j) \partial_j\right) \\
& =-i\hbar\left(-\delta \tilde{b}^j \partial_j(\delta \vec{a} \cdot \vec{p})+\delta \tilde{b}^j \delta \tilde{a}^k \partial_k \partial_j+\delta \tilde{a}^k \partial_k(\delta \vec{b} \cdot \vec{p}) - \delta \tilde{a}^k \delta \tilde{b}^j \partial_k \partial_j\right) \\
& =-i\hbar\left(-\delta \tilde{b}^j(\partial_j  \delta \vec{a}) \cdot \vec{p}-\delta \tilde{b}^j\delta \vec{a}\cdot (\partial_j \vec{p})+\delta \tilde{a}^k (\partial_k\delta \vec{b}) \cdot \vec{p} + \delta \tilde{a}^k \delta \vec{b} \cdot(\partial_k \vec{p})\right) \\
& =-\hbar^2\left(-\delta \tilde{b}^j \delta \tilde{a}^l \vec{u}_l \cdot(\partial_j \vec{u}^k) \partial_k+\delta \tilde{a}^k \delta \tilde{b}^l \vec{u}_l \cdot(\partial_k \vec{u}^j) \partial_j \right)\\
& =-\hbar^2\left(\delta \tilde{b}^j \delta \tilde{a}^l \vec{u}_l \cdot(\Gamma_{j m}^k \vec{u}^m) \partial_k-\delta \tilde{a}^k \delta \tilde{b}^l \vec{u}_l\cdot(\Gamma_{k m}^j \vec{u}^m) \partial_j \right)\\
& =-\hbar^2\left(\delta \tilde{b}^j \delta \tilde{a}^l \Gamma_{j l}^k \partial_k-\delta \tilde{a}^k \delta \tilde{b}^l \Gamma_{k l}^j \partial_j\right) \\
& =-\hbar^2\left(\delta \tilde{b}^j \delta \tilde{a}^l \Gamma_{j l}^k \partial_k-\delta \tilde{a}^j \delta \tilde{b}^l \Gamma_{j l}^k \partial_k\right)=0 \text {. }
\end{aligned}
$$

Where we have noted along that $\partial_k(\delta \vec{a})=\partial_k(\delta \vec{b})=0$ as per Eq. (\ref{derivatives of a}), and in the last line, we note that the indices are dummy and that $\Gamma_{j l}^k=\Gamma_{l j}^k$.
\section*{Declaration of generative AI and AI-assisted technologies in the manuscript preparation process}

During the preparation of this work the author(s) used Gemini Pro in order to help in preparing the LaTex code. After using this tool/service, the author(s) reviewed and edited the content as needed and take(s) full responsibility for the content of the published article.


\begin{thebibliography}{99}

\bibitem{Griffiths}
D.~J.~Griffiths and D.~F.~Schroeter,
{\it Introduction to Quantum Mechanics}, 3rd ed. (Cambridge University Press, Cambridge, 2018).

\bibitem{Gaziorowicz}
S.~Gasiorowicz,
{\it Quantum Physics}, 3rd ed. (Wiley, Hoboken, NJ, 2003).

\bibitem{sakurai}
J.~J.~Sakurai and J.~Napolitano,
{\it Modern Quantum Mechanics}, 2nd ed. (Addison–Wesley, San Francisco, 2010).


\bibitem{Wilson}
Wilson, E. B., Decius, J. C., and Cross, P. C., {\it Molecular Vibrations: The Theory of Infrared and Raman Vibrational Spectra} (McGraw-Hil 1955).

\bibitem{Gatti}
Gatti, F., Lasorne, B., Meyer, H.-D., and  Nauts, A. {\it Applications of Quantum Dynamics in Chemistry (Vol. 98)}. (Springer International Publishing, 2017). 


\bibitem{Meyer68}
 R. Meyer, H.H. Günthard, ''General Internal Motion of Molecules, Classical and Quantum-Mechanical Hamiltonian'', J. Chem. Phys. \textbf{49}, 1510–1520 (1968).
 
\bibitem{Harthock85}
 M. Harthcock, J. Laane, ''Calculation of two-dimensional vibrational potential energy surfaces utilizing prediagonalized basis sets and Van Vleck perturbation methods'', J. Phys. Chem. \textbf{89},  4231–4240 (1985).
 
\bibitem{Nauts85}
 A. Nauts, X. Chapuisat, ''Momentum, quasi-momentum and hamiltonian operators in terms of arbitrary curvilinear coordinates, with special emphasis on molecular hamiltonians'', Mol. Phys. \textbf{55}, 1287–1318 (1985).
  
\bibitem{Chapuisat}
  X. Chapuisat, A. Nauts, J.-P. Brunet, ''Exact quantum molecular Hamiltonians'', Mol. Phys. \textbf{72},  1–31 (1991).

\bibitem{Gatti2009}
 F. Gatti, C. Iung, ''Exact and constrained kinetic energy operators for polyatomic molecules: The polyspherical approach'', Phys. Rep. \textbf{484}, 1–69 (2009).

\bibitem{Castro}
 M. Castro, A. Niño, C. Muñoz-Caro, ''Heuristic computation of the rovibrational G matrix in optimized molecule-fixed axes. Gmat 2.1'', Comput. Phys. Commun. \textbf{181}, 1471–1475, (2010).
 
 \bibitem{Matyus}
 E. Mátyus, G. Czakó, A.G. Császár, E. Mátyus, G. Czakó, A. Császár, ''Toward black-box-type full- and reduced-dimensional variational (ro)vibrational computations'', J. Chem. Phys. \textbf{130}, 28–39 (2009).


\bibitem{shikakhwa_2019physicaE}
M.~S.~Shikakhwa,
``The quantum centripetal force on a free particle confined to the surface of a sphere and a cylinder,''
Physica E {\bf 108}, 249 (2019).

\bibitem{shikakhwa2018_commTP}
M.~S.~Shikakhwa,
``Symmetric surface momentum and centripetal force for a particle on a curved surface,''
Commun. Theor. Phys. {\bf 70}, 263 (2018).

\bibitem{shikakhwa2022_EPJPlus}
M.~S.~Shikakhwa and N.~Chair,
``Constructing Hermitian Hamiltonians for spin‑zero neutral and charged particles on a curved surface: physical approach,''
Eur. Phys. J. Plus {\bf 137}, 560 (2022).

\bibitem{shikakhwa2024_curve}
M.~S.~Shikakhwa and N.~Chair,
``Hamiltonian, geometric momentum and force operators for a spin-zero particle on a curve: physical approach,''
Eur. Phys. J. Plus {\bf 139}, 559 (2024).

\bibitem{Costa}R. C. T. da Costa, ''Quantum mechanics of a particle constrained to a surface,'' Physical Review\textbf{23}, 1982–1987 (1981).
    
\bibitem{Liu2011}
 Q. H. Liu, L. H. Tang, and D. M. Xun, ''Geometric momentum: The proper momentum for a free particle on a two-dimensional sphere'', Physical Review A \textbf{84},  042101 (2011).
 
\bibitem{Lian}
L. D. Lian, L. Z. Zeng, and Q. H. Liu, ''The orbital angular momentum of a particle on a ring: The role of geometric momentum'', Annals of Physics, \textbf{399},  10–18 (2018).

\bibitem{Cortijo}
 A. Cortijo and M. A. H. Vozmediano, ''Effects of topological defects and curvature on the electronic properties of graphene,'' Nuclear Physics B \textbf{763},  293–308 (2007).


\bibitem{quesne2004}
C.~Quesne and V.~M.~Tkachuk, 
``Deformed algebras, position‑dependent effective masses and curved spaces: An exactly solvable Coulomb problem,''
J. Phys. A: Math. Gen. {\bf 37}, 4267 (2004); arXiv:math‑ph/0403047.






\bibitem{DeWitt1}
B.~S.~DeWitt, 
``Point transformations in quantum mechanics,''
Phys. Rev. {\bf 85}, 653 (1952).

\bibitem{DeWitt2}
B.~S.~DeWitt, 
``Dynamical theory in curved spaces. I. A review of the classical and quantum action principles,''
Rev. Mod. Phys. {\bf 29}, 377 (1957).

\bibitem{gruber1971}
G.~R.~Gruber, 
``Quantization in generalized coordinates,''
Found. Phys. {\bf 1}, 227 (1971).

\bibitem{gruber1972a}
G.~R.~Gruber, 
``On quantum mechanical operators in generalized coordinates,''
Am. J. Phys. {\bf 40}, 1537 (1972).

\bibitem{Leaf}
B.~Leaf, 
``Momentum Operators in Curvilinear Coordinates,''
Am. J. Phys. {\bf 39}, 1199 (1971).

\bibitem{Leaf FP}
B.~Leaf, 
``Curvilinear coordinate and momentum operators in configuration representation,''
Found. Phys. {\bf 9}, 575 (1979).


\bibitem{auckland}
Piaras Kelly, 
\emph{Mechanics Lecture Notes Part III: Foundations of Continuum Mechanics}, 
Department of Engineering Science, University of Auckland, New Zealand, 2015.
Available online: http://homepages.engineering.auckland.ac.nz/~pkel015/SolidMechanicsBooks/Part III/ (accessed July 2025).

\bibitem{Dennery}
P.Dennery and a.Krzywicki,
{\it Mathematics for Physicists},  (Dover publication Company, New York, 1995)

\end{thebibliography}
\end{document}